\documentclass[acmsmall,screen,nonacm]{acmart}
\usepackage{booktabs}
\usepackage{tikz}
\usetikzlibrary{arrows.meta,positioning,calc}
\setcopyright{none}
\authorsaddresses{}
\newcommand{\sys}{ContextForge}

\definecolor{ink}{HTML}{213A47}
\definecolor{evidence}{HTML}{006B66}
\definecolor{accent}{HTML}{99451E}
\definecolor{mist}{HTML}{ECF5F3}
\definecolor{haze}{HTML}{EFF3F6}
\begin{document}
\title[ContextForge: On-Demand Context Acquisition]{ContextForge: On-Demand Context Acquisition via Iterative Tool Generation for Multi-Agent Vulnerability Detection}
\author{Ziliang Wang}
\affiliation{%
  \institution{School of Artificial Intelligence, Central South University}
  \city{Changsha}
  \country{China}}
\begin{abstract}
Accurate vulnerability detection often requires a detailed understanding of program context.
Many existing approaches gather context using predefined static analysis rules or a fixed set of retrieval tools.
Yet the evidence needed to assess a potential vulnerability varies from case to case and can change as the analysis progresses.
This mismatch can leave models without crucial evidence while distracting them with irrelevant information.
We argue that context should be assembled on demand rather than fixed in advance.
We present \sys{}, a multi-agent framework for vulnerability detection that acquires context on demand through iterative tool generation.
Rather than restricting large language models to a fixed set of tools, \sys{} uses their code generation capabilities to create retrieval tools tailored to the information needed at each stage.
The agents start from a vulnerability hypothesis and identify the evidence needed to assess it.
They then explore two complementary sources of context: project-level documentation and configuration, and the source code itself.
The agents generate and execute retrieval tools, using feedback from each round to guide the next.
A tiered adjudication process uses the collected evidence to reach a final verdict.
We compared \sys{} with existing baselines using a dataset of 168 function versions from 30 open-source projects.
\sys{} achieved the highest accuracy and F1 score among the methods evaluated, demonstrating the potential of on-demand context acquisition for multi-agent vulnerability detection.

\end{abstract}
\maketitle
\pagestyle{plain}
\thispagestyle{plain}
\section{Introduction}
\label{sec:introduction}

Whether a function is vulnerable can depend on code that lies outside its body.
A function may rely on a condition that its callers are expected to enforce.
The absence of a local check then admits two interpretations: the function may be missing a necessary check, or the project may already guarantee the condition at every relevant call site.
The function alone may not distinguish these cases.
This ambiguity has practical consequences.
In a study of developers using an automated vulnerability detector on their own projects, Steenhoek et al.~\cite{steenhoek2025closing} identified missing context as a major source of false alarms.

Recent work has explored several ways to supply large language models (LLMs) with information beyond the target function.
Yang et al.~\cite{yang2026context} use program analysis to extract context at different levels of abstraction and show that the most useful level varies across models.
VulInstruct~\cite{zhu2026vulinstruct} retrieves historical cases and security specifications to help models reason about expected program behavior.
VulAgent~\cite{wang2026vulagent} formulates vulnerability hypotheses and evaluates them against the available context.
Its authors report that adding code context improves detection accuracy on both PrimeVul and SVEN.
These results raise a further question: \emph{How can a detector acquire the particular evidence it needs to assess a hypothesis as its understanding of the program evolves?}

Two approaches to incorporating program context illustrate the challenge.
One encodes program relationships chosen in advance.
For example, DeepDFA~\cite{steenhoek2024deepdfa} learns to approximate dataflow analysis over control-flow graphs.
Such representations capture useful relationships but do not by themselves tell a detector when to seek evidence beyond those relationships.
The other approach lets agents adapt their search during analysis.
ReAct-Vul~\cite{wen2026reactvul} iteratively refines repository-level program slices, while DREA~\cite{sun2026drea} lets an exploration agent query the repository through a set of read-only tools.
Both can change what they retrieve, but agents must still express new information needs through predefined operations.

Our key observation is that the evidence collected during analysis can change \emph{how} the detector should search next.
Consider again the condition that callers are expected to enforce.
Project documentation may establish that the condition is guaranteed only under a particular configuration.
The question then changes from what the project promises to whether that promise applies to the target function.
Retrieving more callers alone would not answer the new question.
The detector must relate the scope of the documented guarantee to the implementation.
This suggests treating the retrieval procedure itself as something the model can revise as it learns more about the program.

We present \sys{}, a multi-agent framework for \emph{on-demand context acquisition via iterative tool generation}.
The framework starts with candidate vulnerability hypotheses, consolidates overlapping reports, and checks which hypotheses the target function itself contradicts.
For each remaining hypothesis, the agents identify a missing fact and use the LLM's code generation capabilities to construct a retrieval tool tailored to that need.
The agents examine the results of executing the tool and use any remaining uncertainty to guide the next round of tool generation.

\sys{} organizes this process into two complementary loops over the same repository.
The project-context loop examines documentation and configuration to identify the constraints that the project imposes.
The code-context loop examines the implementation to determine how those constraints apply to the case under review.
In particular, a qualification found in project documentation can narrow the question that the code-context loop must resolve.
A tiered adjudication process weighs the resulting evidence to reach a function-level verdict.

We evaluate \sys{} on 168 function versions from 30 open-source projects, organized into 84 pairs from PrimeVul~\cite{ding2025primevul}.
Among the methods evaluated, \sys{} achieves the highest accuracy and F1 score.
The paired evaluation also measures how often a detector correctly classifies both versions of the same function, which aggregate accuracy alone cannot capture.

This paper makes three contributions:
\begin{itemize}
  \item We formulate context acquisition as an iterative process in which evidence gathered for a vulnerability hypothesis guides both the next question and the construction of the tool used to answer it.
  \item We develop \sys{}, a multi-agent framework that implements this process across project documentation, configuration, and source code and integrates the resulting evidence into a single decision.
  \item We compare \sys{} against ten baseline configurations, evaluating both function-level predictions and the ability to distinguish vulnerable functions from their patched counterparts.
\end{itemize}

\section{Background and Related Work}
\label{sec:background}

\subsection{LLM-Based Vulnerability Detection}
\label{sec:llm-detection}

Early approaches based on pretrained code models learned representations of source code for vulnerability prediction.
LineVul~\cite{fu2022linevul}, for example, uses a Transformer to classify functions and localize potentially vulnerable lines.
With the advent of large language models (LLMs), researchers have also examined whether models can explain why a particular piece of code is vulnerable and how a change to the code affects that judgment~\cite{li2025correct,du2026vulrag}.

Evaluating such reasoning requires attention to both the examples used for testing and the context supplied with each example.
Ding et al.~\cite{ding2025primevul} introduced PrimeVul, which combines data deduplication and chronological splitting with a paired evaluation of vulnerable functions and their patched counterparts.
Their results show that models struggle to distinguish the two versions even when they perform well on conventional benchmarks.
Li et al.~\cite{li2025correct} examined a different aspect of the evaluation setting: the information available to the model.
Their CORRECT framework evaluates both predictions and their rationales, showing that judgments about a model's reasoning ability can depend on whether it has access to the relevant program context.

Several approaches supplement the model's own knowledge or divide the reasoning task among agents.
Vul-RAG~\cite{du2026vulrag} distills knowledge about vulnerability causes and fixes from historical cases and retrieves that knowledge at inference time.
VulInstruct~\cite{zhu2026vulinstruct} organizes prior knowledge into general and domain-specific security specifications that describe expected program behavior.
VulAgent~\cite{wang2026vulagent} distributes the formulation and validation of vulnerability hypotheses across specialized agents.
These approaches highlight a distinction between knowing which conditions matter and establishing whether they hold in the project under review.
The latter often requires evidence beyond the target function.

\subsection{Context Acquisition for Vulnerability Detection}
\label{sec:context-acquisition}

\paragraph{Context from program analysis}
Program analysis provides a principled way to identify relationships among program elements.
DeepDFA~\cite{steenhoek2024deepdfa} draws on classical dataflow analysis to learn how information propagates over control-flow graphs.
Other approaches use program structure to select additional information for a detector.
VulnSC~\cite{wu2025vulnsc} retrieves the implementations of callees and uses an LLM to summarize their behavior, making interprocedural information available to function-level models.
Yang et al.~\cite{yang2026context} study several levels of contextual abstraction and find that different LLMs benefit from different levels of detail.

The choice of program relationships determines which evidence such an analysis can expose.
Two hypotheses about the same function may require different information even when the underlying call graph is identical.
A summary of a callee's behavior may resolve one question but say little about the project configuration under which that behavior applies.
Looking farther along the call graph may therefore add irrelevant code without supplying the missing evidence.

\paragraph{Context from agent exploration}
Agents can adapt the scope of repository exploration as evidence accumulates.
RepoAudit~\cite{guo2025repoaudit} explores a repository on demand and uses agent memory to reuse dataflow facts across the analysis.
ReAct-Vul~\cite{wen2026reactvul} combines intra- and interprocedural slicing with reasoning and action to refine the context available to the detector.
DREA~\cite{sun2026drea} separates planning from exploration: a planner identifies the evidence needed to assess a hypothesis, and an explorer gathers that evidence through four read-only repository tools.

These approaches give the detector control over which parts of a repository to examine next.
When the available operations do not directly express a new information need, the agent must compose several operations and reconcile their results.
This raises a complementary question: can the agent revise the retrieval procedure itself as its understanding of the program changes?

\subsection{Tool Generation for LLM Agents}
\label{sec:tool-generation}

ReAct~\cite{yao2023react} interleaves reasoning and action so that observations from the environment can inform subsequent decisions.
Research on tool generation extends this idea by allowing models to define new operations.
CREATOR~\cite{qian2023creator} separates the design and implementation of a tool from its application to a particular problem.
CodeAct~\cite{wang2024codeact} represents actions as executable code, allowing an agent to revise an earlier action or generate a new one in response to an observation.

Recent work has also applied code generation to program analysis.
LLMxCPG~\cite{lekssays2025llmxcpg} trains a model to generate queries over code property graphs and uses the resulting program slices as context for vulnerability detection.
QLCoder~\cite{wang2026qlcoder} starts from descriptions of known vulnerabilities and uses iterative feedback to synthesize CodeQL queries.
These systems illustrate two roles for generated queries: selecting relevant code for a downstream detector and expressing a known vulnerability pattern as an executable analysis.

In \sys{}, the purpose of tool generation is to resolve an outstanding question about a candidate vulnerability.
Even a tool that executes successfully and returns relevant information can leave the question open or reveal a previously unrecognized condition.
The agents use that evidence to decide what remains to be established and how to obtain it from project documentation, configuration, or source code.
Thus, both the information sought and the procedure for retrieving it can change over the course of a single assessment.

\section{Methodology}
\label{sec:methodology}

\subsection{Overview}
\label{sec:overview}

Given a target function \(f\) and its software repository \(R\), our goal is to determine whether \(f\) is vulnerable in the context of the project.
The relevant context depends on the hypothesis under consideration.
Two hypotheses about the same function may rely on different parts of the repository, and evidence that resolves one question may reveal a condition that requires further investigation.
Consequently, a detector may not know in advance either which evidence it will need or how to retrieve it.

\begin{figure}[!htbp]
  \centering
  \scalebox{1}[0.9]{\includegraphics[pagebox=cropbox,width=\linewidth]{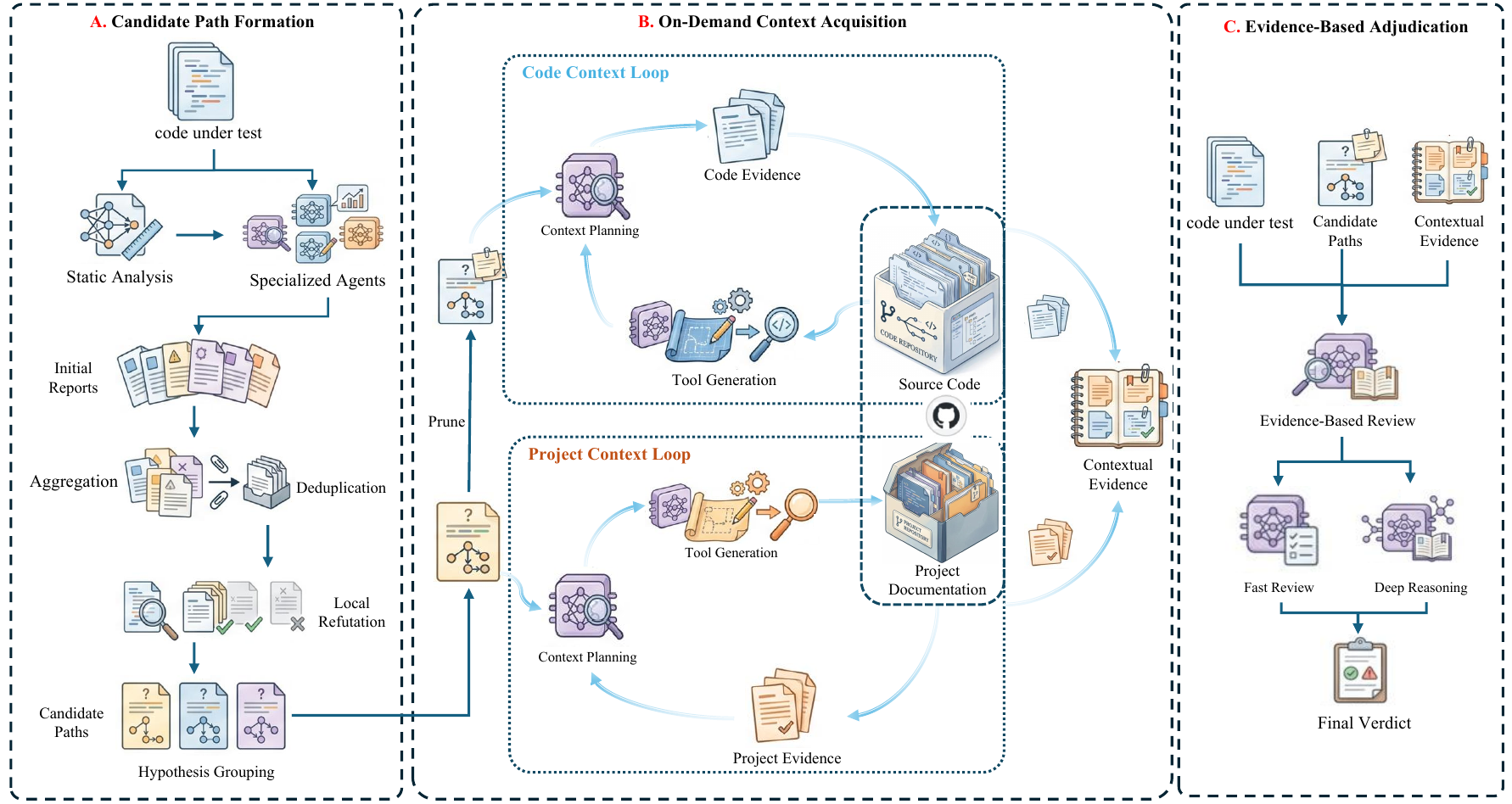}}
  \caption{Overview of \sys{}. (A) Candidate paths are grouped by shared assumptions. (B) The project-context loop runs first. Only groups that it does not rule out proceed to the code-context loop. (C) A tiered review combines the evidence with the candidate paths and the target function to reach a verdict.}
  \Description{Three panels show candidate formation, context acquisition, and adjudication. The central panel shows the project loop below the code loop. Both alternate between planning, tool generation, and evidence collection from a shared repository. The right panel shows fast review and deep reasoning as the two tiers of adjudication.}
  \label{fig:overview}
\end{figure}

As Figure~\ref{fig:overview} illustrates, \sys{} integrates context acquisition into the analysis of each function in three stages:
\begin{enumerate}
  \item \textbf{Candidate path formation.} Static analysis and specialized agents produce initial reports. The framework consolidates overlapping reports, removes candidates contradicted by the target function, and groups the remaining paths by the external assumptions they share.
  \item \textbf{On-demand context acquisition.} For each group, agents identify the missing information and generate retrieval tools to obtain it. Two successive loops examine project-level constraints and their implementation in source code.
  \item \textbf{Evidence-based adjudication.} A tiered review combines the target function, candidate paths, and retrieved evidence to reach a function-level verdict.
\end{enumerate}
The first stage identifies what needs to be established, the second determines how to obtain the relevant evidence, and the third assesses what conclusions the evidence warrants.

\subsection{Candidate Path Formation}
\label{sec:candidate-formation}

A potential vulnerability gives the detector a reason to seek particular information outside the target function.
We use a \emph{candidate path} to describe a possible sequence of program operations and the conditions under which it could give rise to a reported vulnerability.
At this stage, the path represents a hypothesis about program behavior, not a confirmed execution trace.

\subsubsection{Multi-Perspective Analysis}
Different classes of vulnerabilities depend on different aspects of program behavior.
To distribute the analysis across complementary perspectives, \sys{} first extracts local object and value-flow relationships through deterministic static analysis.
It also collects a limited set of definitions directly referenced by the function.
These results provide an initial account of the function's behavior without determining the scope of subsequent repository exploration.

A routing agent selects specialized agents based on the target function.
Each selected agent examines the function from its assigned perspective, while a separate value-flow agent considers the function alongside the static analysis results.
The agents produce their reports independently.
When a candidate depends on a condition outside the function, an agent may state that condition as an assumption without first establishing that it holds.
This division of labor allows the initial analysis to prioritize recall while leaving the assessment of external conditions to later stages.

\subsubsection{Report Aggregation and Local Refutation}
Several agents may describe the same underlying behavior from different perspectives.
An aggregation agent consolidates overlapping reports into candidates while retaining the identifiers of the contributing reports and the associated program locations.
The framework checks whether the aggregate output accounts for the input report identifiers.
This check makes omissions detectable without requiring the original reports to remain separate candidates.

A local review then asks whether the target function itself contradicts a necessary condition of each candidate.
To remove a candidate, the review must provide a rationale and cite locations in the target function that support the refutation.
If the review cannot establish a contradiction, the candidate remains eligible for further analysis.
For retained candidates, the review records which assumptions still require evidence from outside the function.

\subsubsection{Hypothesis Grouping}
Report aggregation removes duplicate descriptions of a potential problem.
Hypothesis grouping serves a different purpose: it allows distinct candidate paths to share an investigation when they depend on the same external condition.
We represent a hypothesis group as
\begin{equation}
  G_i = \langle h_i, \mathcal{P}_i \rangle,
  \label{eq:hypothesis-group}
\end{equation}
where \(h_i\) is the shared external assumption and \(\mathcal{P}_i\) is the set of candidate paths that depend on it.
Paths associated with different program locations or weakness categories may belong to the same group.
Conversely, a common weakness category alone does not establish that two paths require the same evidence.

A triage agent consolidates and prioritizes candidates under a per-function group budget.
The framework records which candidates enter each group and which are not selected.
Each selected group becomes the unit of context acquisition, with its member paths available throughout the assessment.

\subsection{On-Demand Context Acquisition via Iterative Tool Generation}
\label{sec:on-demand-context}

The planner may know which fact it needs without knowing which file contains it.
\sys{} separates these two decisions: the planner specifies an information need, and a tool builder generates a program to locate relevant passages in the repository.
Both the project and code context loops use this division of labor.

\subsubsection{Iterative Tool Generation}
\label{sec:iterative-tool-generation}
For hypothesis group \(G_i\), the planner begins round \(t\) with the state
\begin{equation}
  S_i^t = \langle G_i, F_i^t, H_i^t, E_i^t \rangle .
  \label{eq:context-state}
\end{equation}
Here, \(F_i^t\) contains retained facts, \(H_i^t\) indexes earlier retrievals, and \(E_i^t\) contains the most recent passages.
The planner reads the target function \(f\) and this state to decide whether the current loop can resolve an outstanding question about \(h_i\).
If so, it issues a request \(q_i^t\) in natural language.
The builder receives the request, the retrieval history, and repository metadata \(M\), including the top-level directory listing.
One retrieval round proceeds as follows:
\begin{equation}
  \begin{aligned}
    q_i^t     &= \operatorname{Plan}(f, S_i^t), \\
    T_i^t     &= \operatorname{Generate}(q_i^t, H_i^t, M), \\
    L_i^t     &= \operatorname{Execute}(T_i^t, R), \\
    E_i^{t+1} &= \operatorname{Window}(R, L_i^t), \\
    S_i^{t+1} &= \operatorname{Update}(S_i^t, q_i^t, L_i^t, E_i^{t+1}).
  \end{aligned}
  \label{eq:retrieval-round}
\end{equation}
The framework checks the generated program \(T_i^t\) against its read-only policy before execution.
The program returns locations \(L_i^t\), each comprising a file path and an anchor line.
The executor then extracts a window around each accepted anchor.
The planner interprets the resulting passages and can request a different tool in the next round.

\subsubsection{Repository Navigation with Bounded Context}
\label{sec:context-management}
The window bounds what the planner reads, not where the tool can search.
Each retrieval returns at most five passages, each extending up to 40 lines on either side of its anchor.
Each passage records its file, absolute line range, anchor, and the file's line count.
If a passage ends mid-definition, the planner can request the adjacent lines.
If it reveals a new dependency, the planner can name that dependency without specifying its location.

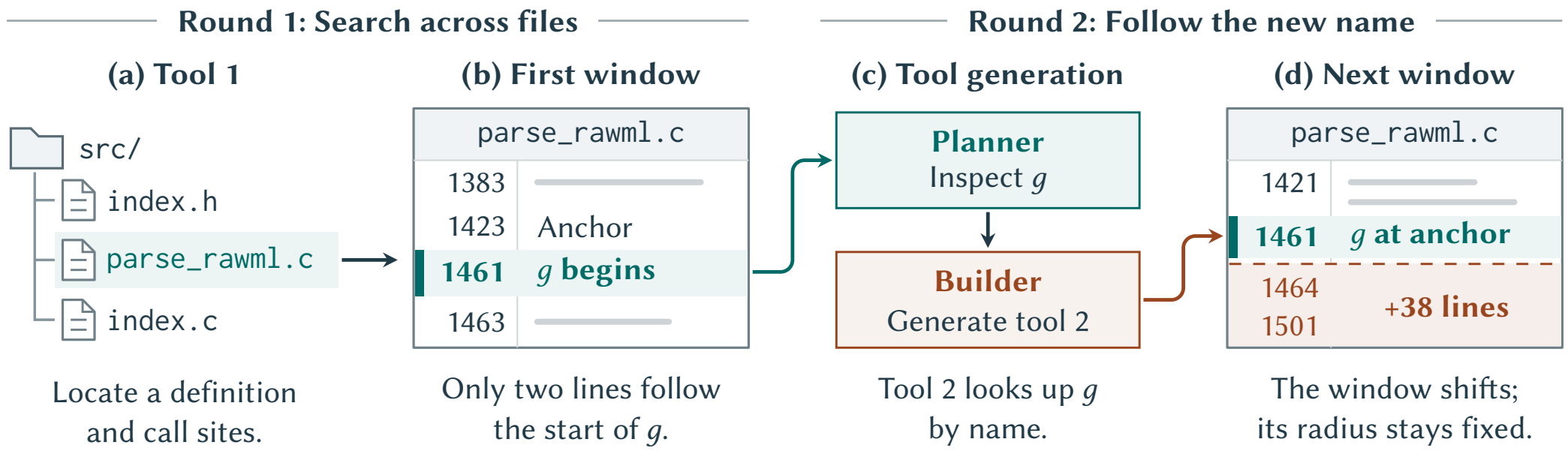
\begin{figure}[!htbp]
  \centering
\begin{tikzpicture}[
  x=1pt,y=1pt,inner sep=0pt,outer sep=0pt,
  text=ink,font=\sffamily\footnotesize,
  heading/.style={font=\sffamily\bfseries\footnotesize},
  filename/.style={font=\ttfamily\footnotesize},
  flow/.style={-{Stealth[length=3.7pt,width=3.7pt]},draw=ink,line width=.9pt},
  paper/.style={draw=ink!65,fill=white,line width=.6pt,line join=round},
  faint/.style={line width=1.5pt,line cap=round,draw=ink!23},
  summary/.style={align=center},
  pics/window/.style={code={
    \draw[paper] (-42,-30) rectangle (42,30);
    \fill[haze] (-41.6,17) rectangle (41.6,29.6);
    \node[filename] at (0,23.5) {parse\_rawml.c};
    \draw[ink!20] (-42,17) -- (42,17) (-16,17) -- (-16,-30);
  }},
  pics/file/.style={code={
    \draw[paper] (-4,-5) -- (4,-5) -- (4,2) -- (1,5) -- (-4,5) -- cycle;
    \draw[draw=ink!65,line width=.55pt] (1,5) -- (1,2) -- (4,2)
      (-2,0) -- (2,0) (-2,-2.5) -- (2,-2.5);
  }}
]
  \foreach \x/\titletext in {94/{Round 1: Search across files},298/{Round 2: Follow the new name}} {
    \draw[ink!45,line width=.5pt] (\x-93,110) -- (\x+93,110);
    \node[heading,fill=white,inner xsep=5pt] at (\x,110) {\titletext};
  }
  \node[heading] at (43,96) {(a) Tool 1};
  \node[heading] at (145,96) {(b) First window};
  \node[heading] at (247,96) {(c) Tool generation};
  \node[heading] at (349,96) {(d) Next window};

  \begin{scope}[shift={(43,58)}]
    \draw[draw=ink!75,fill=haze,line width=.6pt]
      (-41,15) -- (-41,25) -- (-36,25) -- (-34,23) -- (-28,23) -- (-28,15) -- cycle;
    \node[filename,anchor=west] at (-24,20) {src/};
    \draw[ink!55,line width=.65pt] (-35,14) -- (-35,-23) -- (-30,-23)
      (-35,7) -- (-30,7) (-35,-8) -- (-30,-8);
    \fill[mist] (-30,-15) rectangle (41,-1);
    \foreach \y in {7,-8,-23} {\pic at (-24,\y) {file};}
    \node[filename,anchor=west] at (-17,7) {index.h};
    \node[filename,anchor=west,text=evidence] at (-17,-8) {parse\_rawml.c};
    \node[filename,anchor=west] at (-17,-23) {index.c};
  \end{scope}

  \begin{scope}[shift={(145,58)}]
    \pic {window};
    \node[anchor=east] at (-19,11.5) {1383};
    \draw[faint] (-11,11.5) -- (30,11.5);
    \node[anchor=east] at (-19,.5) {1423};
    \node[anchor=west] at (-11,.5) {Anchor};
    \fill[mist] (-41.6,-17) rectangle (41.6,-5.5);
    \fill[evidence] (-41.6,-17) rectangle (-39.5,-5.5);
    \node[anchor=east,heading,text=evidence] at (-19,-11) {1461};
    \node[anchor=west,heading,text=evidence] at (-11,-11) {$g$ begins};
    \node[anchor=east] at (-19,-23.5) {1463};
    \draw[faint] (-11,-23.5) -- (22,-23.5);
  \end{scope}

  \begin{scope}[shift={(247,58)}]
    \draw[fill=mist,draw=evidence,line width=.55pt] (-38,5) rectangle (38,29);
    \node[heading,text=evidence] at (0,22) {Planner};
    \node at (0,12) {Inspect $g$};
    \draw[flow] (0,4) -- (0,-5);
    \draw[fill=accent!7,draw=accent,line width=.55pt] (-38,-30) rectangle (38,-6);
    \node[heading,text=accent] at (0,-13) {Builder};
    \node at (0,-23) {Generate tool 2};
  \end{scope}

  \begin{scope}[shift={(349,58)}]
    \pic {window};
    \node[anchor=east] at (-19,11.5) {1421};
    \draw[faint] (-11,11.5) -- (20,11.5) (-11,6.5) -- (30,6.5);
    \fill[mist] (-41.6,-7.5) rectangle (41.6,3);
    \fill[evidence] (-41.6,-7.5) rectangle (-39.5,3);
    \node[anchor=east,heading,text=evidence] at (-19,-2) {1461};
    \node[anchor=west,heading,text=evidence] at (-11,-2) {$g$ at anchor};
    \fill[accent!9] (-41.6,-29.6) rectangle (41.6,-9);
    \draw[accent,dashed,line width=.55pt] (-41.5,-9) -- (41.5,-9);
    \node[anchor=east,text=accent] at (-19,-15) {1464};
    \node[anchor=east,text=accent] at (-19,-24.5) {1501};
    \node[heading,text=accent] at (13,-19.5) {+38 lines};
  \end{scope}

  \draw[flow] (85,50) -- (99,50);
  \draw[flow,draw=evidence,rounded corners=3pt] (188,47) -- (198,47) -- (198,75) -- (208,75);
  \draw[flow,draw=accent,rounded corners=3pt] (286,40) -- (296,40) -- (296,56) -- (306,56);

  \node[summary] at (43,12) {Locate a definition\\and call sites.};
  \node[summary] at (145,12) {Only two lines follow\\the start of $g$.};
  \node[summary] at (247,12) {Tool 2 looks up $g$\\by name.};
  \node[summary] at (349,12) {The window shifts;\\its radius stays fixed.};
\end{tikzpicture}
  \caption{Two retrieval rounds in \texttt{libmobi} (PrimeVul 198566, group G1). We follow one file across rounds. The name of \(g\), \texttt{mobi\_reconstruct\_infl\_v1}, first appears near the end of the initial window.}
  \Description{The first tool returns windows in three files. In parse_rawml.c, a function begins at line 1461, two lines before the window ends. The planner requests that function and the builder generates a lookup by name. The next window centers on line 1461 and extends through line 1501.}
  \label{fig:retrieval-trace}
\end{figure}

In Figure~\ref{fig:retrieval-trace}, neither the initial request nor the first tool names \(g\).
The planner learns its name from line 1461 of \texttt{parse\_rawml.c} and includes it in the next request.
The builder generates a new tool that locates \(g\) by name rather than by a fixed line number.
The resulting window shifts from lines 1383--1463 to 1421--1501, exposing 38 additional lines.

\paragraph{Memory across rounds}
Only the latest raw passages remain in \(E_i^t\).
The planner retains up to five facts in \(F_i^t\), while \(H_i^t\) records prior goals, outcomes, and visited locations.
In the \texttt{libmobi} trace, the planner retained three facts from the first retrieval before requesting the second.
The index grows with the retrieval history, but the planner need not reread earlier passages.
The framework keeps those passages in the retrieval record for adjudication.

\subsubsection{Project Context Loop}
\label{sec:project-context}
The project loop runs first. Its planner and builder receive a list of documentation files to help locate architectural conventions, interface contracts, and configuration constraints relevant to \(h_i\).
The loop examines non-source artifacts for up to three rounds.
It can dismiss a group only if the planner cites retrieved evidence that rules out the shared assumption.
The planner may instead pass a question to the code loop as soon as it requires implementation evidence.
Any group still open when the project budget expires also passes to the code loop.

\subsubsection{Code Context Loop}
\label{sec:code-context}
The code planner inherits the project facts and retrieval index, but not the raw document passages.
It considers these facts alongside \(f\) and the member paths to determine whether the implementation satisfies the relevant project constraints.
The code loop has a separate budget of five rounds.
If the planner considers \(h_i\) refuted, it records the supporting evidence and proposes dismissal.
Otherwise, it requests adjudication when further retrieval is unwarranted or the budget expires.
Unlike a project-level rejection, a proposed code-level dismissal always undergoes separate review.

\subsection{Evidence-Based Adjudication}
\label{sec:adjudication}

The agents that gather evidence form provisional judgments during exploration.
For each group that completes the code-context loop, a separate adjudicator reviews the target function, the member paths, the shared assumption, and the evidence underlying the code planner's proposal.
To assemble the review context, \sys{} gives priority to original passages cited during exploration and merges overlapping passages while preserving their source locations.

The adjudicator allocates reasoning effort in two tiers.
The code planner's proposal determines which tier a group enters.

\paragraph{Fast review}
Groups that the code planner proposes to dismiss first undergo a batched review with extended reasoning disabled.
A group exits at this tier only if the adjudicator agrees with the proposed refutation and assigns high confidence to that judgment.

\paragraph{Deep reasoning}
Groups for which the code planner requests adjudication enter this tier directly.
Groups that do not meet the fast review's exit criterion also proceed to this tier.
The adjudicator examines each group separately with extended reasoning enabled, so that its assessment focuses on the evidence associated with that group.

Let \(\mathcal{G}\) denote the set of groups that reach adjudication, and let \(D(G_i) \in \{0,1\}\) denote the final verdict for group \(G_i\), with \(1\) indicating a reported vulnerability.
The function-level prediction is
\begin{equation}
  \hat{y}(f) =
  \begin{cases}
    1, & \text{if } \exists\, G_i \in \mathcal{G} \text{ such that } D(G_i)=1, \\
    0, & \text{otherwise}.
  \end{cases}
  \label{eq:function-verdict}
\end{equation}
Thus, a single positive group verdict suffices for a positive function-level prediction.
A negative prediction means that the assessment produced no positive group verdict under the available evidence and analysis budget.

\section{Experimental Setup}
\label{sec:experimental-setup}

\subsection{Dataset}
\label{sec:dataset}

Function-level benchmarks often provide the target function in isolation, whereas repository-level analysis requires access to the project as it existed when that version of the function was in use.
To support this analysis, we constructed a repository-level dataset from the paired test split of PrimeVul~\cite{ding2025primevul}.
The dataset comprises 168 function versions from 30 open-source projects, organized into 84 pairs.
Each pair contains the versions of a function before and after a patch.

For each version, we reconstructed the complete source tree at the corresponding commit and verified that the target function matched the source in that snapshot.
We then reviewed the original labels in the context of the corresponding repositories and revised the labels of 17 function versions.
Each sample links the target function to its repository snapshot and records both the original PrimeVul label and the label after review.
We use the revised labels for the baseline comparison (RQ1).
For the ablation studies (RQ2 and RQ3), we use the original PrimeVul labels for the primary analyses and the revised labels for supplementary analyses.

We evaluated the two versions of each function independently.
We used commit identifiers to locate the snapshots but did not supply the model with commit metadata, labels, patches, or information about the paired version.

\subsection{Experimental Settings}
\label{sec:experimental-settings}

\paragraph{Backbone model}
We used DeepSeek as the backbone of \sys{} and set the sampling temperature to zero.
To limit computational cost, we enabled extended reasoning only for groups that reached the deep reasoning tier of adjudication.
We kept the agent prompts and system configuration fixed across the evaluation samples.

\paragraph{Baselines}
We compared \sys{} with six baselines in ten configurations (Table~\ref{tab:overall-effectiveness}):
\begin{itemize}
  \item \textbf{Cppcheck} flags a function if it reports an error or warning (Err+Warn) or any diagnostic (All) within the function's source range.
  \item \textbf{Direct} uses DeepSeek or Claude Sonnet~4 to classify the target function without repository retrieval. We disabled extended reasoning for DeepSeek.
  \item \textbf{Thinking} uses the same prompt and target function as DeepSeek Direct but enables extended reasoning.
  \item \textbf{VulInstruct}~\cite{zhu2026vulinstruct} retrieves prior cases and security specifications to guide detection. We used the KnowledgeRAG configuration with Claude Sonnet~4.
  \item \textbf{VulAgent}~\cite{wang2026vulagent} uses specialized agents to propose and validate vulnerability hypotheses. We used the released predictions for DeepSeek V3.1, GPT-4o, and Qwen3.
  \item \textbf{ReAct-Vul}~\cite{wen2026reactvul} iteratively refines repository context through program slicing. We used its public implementation with the same backbone and repository snapshots as \sys{}.
\end{itemize}
For both Claude Sonnet~4 configurations, we used only the archived first-stage predictions, before any label-assisted review.

\paragraph{Evaluation metrics}
We report accuracy, precision, recall, and F1 for the function versions covered by each method (Table~\ref{tab:overall-effectiveness}).
Pairwise metrics require predictions for both versions and opposite labels within the pair.
All 84 pairs have opposite labels in PrimeVul, and 67 retain opposite labels after review.
Following PrimeVul and VulAgent~\cite{ding2025primevul,wang2026vulagent}, we also measure how often the detector classifies both versions of a pair correctly (P-C) or reverses their labels (P-R).
The vulnerability pairwise score (VPS) is the difference between these two rates, \(\mathrm{VPS}=\text{P-C}-\text{P-R}\).

\clearpage
\section{Experimental Results}
\label{sec:results}

\subsection{Overall Effectiveness (RQ1)}
\label{sec:overall-effectiveness}

\noindent\textit{RQ1: Does \sys{} detect vulnerabilities more accurately than existing methods?}

Table~\ref{tab:overall-effectiveness} compares \sys{} with existing methods on a dataset of 168 function versions from 30 open-source projects using the revised labels.
Across the samples evaluated by each method, \sys{} achieved the highest accuracy (81.0\%), precision (81.8\%), and F1 score (83.5\%).
It also ranked first on both P-C (53.7\%) and VPS (52.2\%).

\begin{table}[!ht]
  \caption{Detection performance on 168 function versions from 30 projects using the revised labels.}
  \label{tab:overall-effectiveness}
  \centering
  \footnotesize
  \setlength{\tabcolsep}{2pt}
  \renewcommand{\arraystretch}{1.15}
  \begin{tabular*}{\linewidth}{@{\extracolsep{\fill}}llrrrrrrrrr@{}}
    \toprule
    & & \multicolumn{5}{c}{Function-level evaluation} & \multicolumn{4}{c}{Pairwise evaluation} \\
    \cmidrule(lr){3-7}\cmidrule(l){8-11}
    Method & Backbone & $N$ & Acc.\,$\uparrow$ & P\,$\uparrow$ & R\,$\uparrow$ & F1\,$\uparrow$
      & $n$ & P-C\,$\uparrow$ & P-R\,$\downarrow$ & VPS\,$\uparrow$ \\
    \midrule
    Cppcheck (Err+Warn) & -- & 168 & 48.8 & 80.0 & 12.6 & 21.8 & 67 & 1.5 & \textbf{0.0} & 1.5 \\
    Cppcheck (All) & -- & 168 & 53.6 & 63.9 & 41.1 & 50.0 & 67 & 3.0 & \textbf{0.0} & 3.0 \\
    \addlinespace
    Direct & DeepSeek & 168 & 62.5 & 64.0 & 76.8 & 69.9 & 67 & 13.4 & \textbf{0.0} & 13.4 \\
    Thinking & DeepSeek & 168 & 66.1 & 68.3 & 74.7 & 71.4 & 67 & 38.8 & 11.9 & 26.9 \\
    Direct & Claude Sonnet 4 & 162 & 59.9 & 58.7 & \textbf{98.9} & 73.7 & 64 & 4.7 & \textbf{0.0} & 4.7 \\
    \addlinespace
    VulInstruct & Claude Sonnet 4 & 162 & 59.9 & 58.9 & 96.7 & 73.3 & 64 & 4.7 & \textbf{0.0} & 4.7 \\
    VulAgent & DeepSeek V3.1 & 168 & 49.4 & 58.1 & 37.9 & 45.9 & 67 & 16.4 & 17.9 & $-1.5$ \\
    VulAgent & GPT-4o & 168 & 60.7 & 66.7 & 61.1 & 63.7 & 67 & 28.4 & 11.9 & 16.4 \\
    VulAgent & Qwen3 & 164 & 67.7 & 68.5 & 79.6 & 73.6 & 65 & 33.8 & 7.7 & 26.2 \\
    ReAct-Vul & DeepSeek & 168 & 60.1 & 68.4 & 54.7 & 60.8 & 67 & 28.4 & 11.9 & 16.4 \\
    \midrule
    \textbf{\sys{}} & DeepSeek & 168 & \textbf{81.0} & \textbf{81.8} & 85.3 & \textbf{83.5}
      & 67 & \textbf{53.7} & 1.5 & \textbf{52.2} \\
    \bottomrule
  \end{tabular*}
  \par\smallskip
  \begin{minipage}{\linewidth}
    \footnotesize
    $N$ counts the function versions evaluated by each method. $n$ counts pairs for which both
    versions were evaluated and the revised labels differ. All scores are percentages.
    Arrows indicate the preferred direction, and boldface marks the best score in each column.
  \end{minipage}
\end{table}

\paragraph{Static analysis and standalone language models}
When restricted to errors and warnings, Cppcheck achieved 80.0\% precision but only 12.6\% recall.
Including all diagnostics raised recall to 41.1\% but increased the number of false positives from 3 to 22.
Standalone language models achieved higher recall, often at the cost of precision.
For example, Claude Sonnet 4 achieved 98.9\% recall but only 58.7\% precision.
With extended reasoning enabled, DeepSeek Thinking achieved 66.1\% accuracy and an F1 score of 71.4\%.
Using the same backbone, \sys{} improved accuracy by 14.9 percentage points and F1 by 12.1 percentage points, with 15 fewer false positives and 10 fewer false negatives.
These results suggest that extended reasoning alone may not compensate for the context missing from an isolated function.

\paragraph{Context-aware methods}
\sys{} achieved higher accuracy and F1 scores than VulInstruct, VulAgent, and ReAct-Vul.
ReAct-Vul provides a particularly relevant comparison because it also explores repository context iteratively.
With the same DeepSeek backbone and the same 168 function versions, \sys{} outperformed ReAct-Vul by 20.8 percentage points in accuracy and 22.7 percentage points in F1.
One possible explanation is how the two methods acquire context.
Different hypotheses may require evidence that a predefined set of retrieval tools cannot readily obtain.
\sys{} generates tools to address the information missing from the current analysis and adapts subsequent queries to the evidence it retrieves.
We examine the contribution of this mechanism in RQ2.

\paragraph{Distinguishing vulnerable and patched versions}
High recall on individual functions does not necessarily translate into accurate discrimination between versions of the same function.
Although Claude Sonnet 4 and VulInstruct both achieved recall above 96\%, each correctly classified both versions in only 3 of 64 pairs (4.7\%).
Of the 67 pairs whose labels differed after review, \sys{} correctly classified both versions in 36 pairs and reversed the labels in only one.
DeepSeek Thinking correctly classified 26 pairs and reversed the labels in eight.
Consequently, \sys{} achieved a VPS of 52.2\%, nearly twice that of the strongest baseline, DeepSeek Thinking (26.9\%).

\paragraph{Answer to RQ1}
\sys{} achieved the highest function-level F1 score and the highest pairwise score among the methods evaluated.
Its gains in both settings suggest that acquiring context on demand can help detectors identify vulnerable functions while distinguishing them from their patched counterparts.

\subsection{Effectiveness of Iterative Tool Generation (RQ2)}
\label{sec:tool-generation-results}

\noindent\textit{RQ2: How does iterative tool generation affect the effectiveness and efficiency of on-demand context acquisition?}

We compared four strategies using the same initial hypothesis groups, repository snapshots, and final adjudicator.
Strategy~A performs no additional retrieval. Strategy~B ranks statically extracted snippets by relevance to each hypothesis.
Our primary comparison holds the dual-loop architecture fixed: strategy~C selects from predefined tools, whereas strategy~D (\sys{}) generates tools on demand.
We computed 95\% confidence intervals (CIs) using a paired bootstrap with 50,000 resamples of entire repositories.

\begin{table}[!ht]
  \caption{Context acquisition and computational cost across 168 function versions (RQ2.1--RQ2.2).}
  \label{tab:acquisition-cost}
  \centering
  \footnotesize
  \setlength{\tabcolsep}{3pt}
  \renewcommand{\arraystretch}{1.04}
  \begin{tabular*}{\linewidth}{@{\extracolsep{\fill}}lrrrr@{}}
    \toprule
    Metric & A: No retrieval & B: Static & C: Fixed tools & D: Generated tools \\
    \midrule
    \multicolumn{5}{@{}l}{\textit{RQ2.1: Retrieval reliability and evidence use}} \\
    Successful project steps (\%)       & -- & -- & 100.0 & 98.4 \\
    Project steps returning snippets (\%) & -- & -- & 71.1 & 82.4 \\
    Successful code steps (\%)          & -- & 100.0 & 98.9 & 99.9 \\
    Code steps returning snippets (\%)  & -- & 100.0 & 84.7 & 90.3 \\
    Target symbol hit rate (\%)         & -- & -- & 77.6 & 85.5 \\
    Groups citing retrieved evidence (\%) & 0.0 & 56.4 & 84.0 & 84.8 \\
    Retrieved snippets cited (\%)       & -- & 17.8 & 34.1 & 34.9 \\
    Characters in cited snippets per group & 0 & 2,450 & 4,390 & 5,214 \\
    \midrule
    \multicolumn{5}{@{}l}{\textit{RQ2.2: Retrieval efficiency and computational cost}} \\
    Code rounds per group               & 0.00 & 1.00 & 2.98 & 2.79 \\
    Groups reaching five rounds (\%)    & 0.0 & 0.0 & 7.8 & 4.9 \\
    Backend LLM calls per version       & 5.8 & 5.8 & 38.5 & 36.4 \\
    Estimated total tokens per version  & 38,492 & 60,960 & 148,103 & 149,739 \\
    \bottomrule
  \end{tabular*}
  \par\smallskip
  \begin{minipage}{\linewidth}
    \footnotesize
    A dash means not applicable. A symbol hit requires a snippet containing a requested identifier.
    Backend calls include retrieval and adjudication.
  \end{minipage}
\end{table}

\paragraph{RQ2.1: Retrieval reliability and relevance}
Static retrieval returned snippets at every step (Table~\ref{tab:acquisition-cost}), yet the adjudicator cited only 17.8\% of them.
Iterative retrieval nearly doubled this share to 34.1\% with predefined tools and 34.9\% with generated tools.

Replacing predefined tools with generated tools increased the proportion of steps returning snippets from 71.1\% to 82.4\% in the project context loop and from 84.7\% to 90.3\% in the code context loop.
Among steps that named a target symbol, the hit rate rose from 77.6\% to 85.5\%, a gain of 7.90 percentage points (95\% CI: $[4.11, 11.54]$).
The adjudicator cited repository evidence for similar proportions of hypothesis groups (84.0\% vs.\ 84.8\%), but the cited snippets contained 18.8\% more characters per group with generated tools.

\paragraph{RQ2.2: Retrieval efficiency and computational cost}
Although \sys{} generates executable code during retrieval, it needed fewer code retrieval rounds per hypothesis group than the predefined-tool variant (2.79 vs.\ 2.98).
The proportion of groups reaching the five-round limit fell from 7.8\% to 4.9\%, and the mean number of backend model calls per function version fell from 38.5 to 36.4.

The original token estimates in Table~\ref{tab:acquisition-cost} were higher for both iterative strategies than for A and B.
The estimated gap between D and C was 1,636 tokens per version (95\% CI: $[-2{,}229, 5{,}685]$).
Appendix~\ref{app:feedback} revisits this comparison using archived usage records.

\begin{table}[!ht]
  \caption{Detection performance (\%) by context acquisition strategy on all 168 function versions (RQ2.3).}
  \label{tab:acquisition-detection}
  \centering
  \footnotesize
  \setlength{\tabcolsep}{2pt}
  \renewcommand{\arraystretch}{1.06}
  \begin{tabular*}{\linewidth}{@{\extracolsep{\fill}}lrrrrrrrrrr@{}}
    \toprule
    & \multicolumn{5}{c}{Original PrimeVul labels (84 pairs)}
    & \multicolumn{5}{c}{Revised labels (67 pairs)} \\
    \cmidrule(lr){2-6}\cmidrule(l){7-11}
    Strategy & Acc.\,$\uparrow$ & F1\,$\uparrow$ & P-C\,$\uparrow$ & P-R\,$\downarrow$ & VPS\,$\uparrow$
             & Acc.\,$\uparrow$ & F1\,$\uparrow$ & P-C\,$\uparrow$ & P-R\,$\downarrow$ & VPS\,$\uparrow$ \\
    \midrule
    A: No additional retrieval & 62.5 & 65.6 & 29.8 & 4.8 & 25.0 & 71.4 & 75.3 & 37.3 & 6.0 & 31.3 \\
    B: Hypothesis-ranked static context & 62.5 & 67.4 & 32.1 & 7.1 & 25.0 & 70.2 & 75.5 & 38.8 & 7.5 & 31.3 \\
    C: Predefined tools (v2) & 60.7 & 65.6 & 26.2 & 4.8 & 21.4 & 70.8 & 75.9 & 32.8 & 4.5 & 28.4 \\
    \midrule
    \textbf{D: \sys{}} & \textbf{70.8} & \textbf{73.2} & \textbf{42.9} & \textbf{1.2} & \textbf{41.7}
      & \textbf{81.0} & \textbf{83.5} & \textbf{53.7} & \textbf{1.5} & \textbf{52.2} \\
    \bottomrule
  \end{tabular*}
  \par\smallskip
  \begin{minipage}{\linewidth}
    \footnotesize
    The original labels are primary for RQ2; the revised labels are supplementary. Accuracy and F1 use
    all 168 versions. P-C, P-R, and VPS use only pairs with opposite labels.
  \end{minipage}
\end{table}

\paragraph{RQ2.3: Downstream detection performance}
Under the original PrimeVul labels, static retrieval and no additional retrieval both yielded 62.5\% accuracy (Table~\ref{tab:acquisition-detection}).
Despite its higher citation rate, iterative retrieval with predefined tools achieved only 60.7\% accuracy.

Replacing predefined tools with generated tools raised accuracy from 60.7\% to 70.8\%, F1 from 65.6\% to 73.2\%, and VPS from 21.4\% to 41.7\%, the highest scores among the four strategies.
The accuracy gain was 10.12 percentage points across all 168 function versions (95\% CI: $[5.15, 15.48]$).
On the 108 versions added after the 60-version pilot, the gain was 12.04 percentage points (95\% CI: $[5.56, 18.52]$).

Under the revised labels, \sys{} again ranked first, with 81.0\% accuracy, an F1 score of 83.5\%, and a VPS of 52.2\%.
The accuracy gap between the two iterative strategies was unchanged because they made identical predictions on all 17 versions whose labels changed.

Different hypotheses can require different kinds of evidence.
Static analysis limits the candidate snippets to those its extraction rules identify.
With predefined tools, agents can choose what to retrieve, but the available operations constrain how they search.
By generating tools, \sys{} can also adapt the retrieval procedure to each hypothesis and the evidence gathered in earlier rounds.

\paragraph{Answer to RQ2}
Compared with predefined tools, \sys{} located requested symbols more often, used fewer retrieval rounds, and achieved higher detection accuracy.
These results suggest that repository-level vulnerability detection benefits from tailoring the retrieval procedure to the evidence each hypothesis requires.

\newpage
\subsection{Interaction Between Tool Generation and Iterative Feedback (RQ3)}
\label{sec:feedback-results}

\noindent\textit{RQ3: How do tool generation and iterative feedback interact in on-demand context acquisition?}

In RQ2, both C and D could revise their retrieval goals after each round.
To test whether the benefit of tool generation depends on this ability, we crossed tool type (predefined or generated) with retrieval strategy (open or closed loop) in a $2 \times 2$ factorial study.

\paragraph{Experimental design}
We designed this follow-up after observing the RQ2 results and specified the comparisons before running the two open-loop variants.
Both variants execute the same plan, fixed in advance for each hypothesis group.
E uses predefined tools, whereas F generates a tool for each planned goal.
Both synthesize the evidence once, after retrieval ends.
We reused the closed-loop runs from RQ2: C uses predefined tools and D (\sys{}) generates tools.
Both can revise subsequent goals, pass findings from the project loop to the code loop, and stop early.
The comparison therefore evaluates these strategies as a whole, including how they summarize and transfer evidence.

All four configurations shared the same 910 initial hypothesis groups, repository snapshots, retrieval limits, and final adjudicator.
Our primary comparison was D versus F on accuracy under the original PrimeVul labels.
We computed paired 95\% percentile CIs by resampling the 30 repositories 50,000 times, keeping all four predictions for each function version together.

\begin{table}[!ht]
  \caption{Retrieval, detection, and computational effort on 168 function versions (RQ3).}
  \label{tab:feedback-cells}
  \centering
  \footnotesize
  \setlength{\tabcolsep}{2pt}
  \renewcommand{\arraystretch}{1.08}
  \begin{tabular*}{\linewidth}{@{\extracolsep{\fill}}llrrrrrrr@{}}
    \toprule
    & & \multicolumn{2}{c}{Retrieval (\%)} & \multicolumn{3}{c}{Original labels (\%)} & \multicolumn{2}{c}{Effort} \\
    \cmidrule(lr){3-4}\cmidrule(lr){5-7}\cmidrule(l){8-9}
    Tools & Loop & Symbol hit & Cited & Acc. & F1 & VPS & Steps/group & Calls/version \\
    \midrule
    E: Predefined & Open   & 77.1 & 22.4 & 63.7 & 67.0 & 27.4 & 3.99 & 44.74 \\
    F: Generated  & Open   & 84.5 & 22.1 & 60.7 & 64.1 & 21.4 & 3.99 & 44.69 \\
    \addlinespace
    C: Predefined & Closed & 77.6 & 34.1 & 60.7 & 65.6 & 21.4 & 1.98 & 38.54 \\
    D: Generated  & Closed & \textbf{85.5} & \textbf{34.9} & \textbf{70.8} & \textbf{73.2} & \textbf{41.7} & \textbf{1.79} & \textbf{36.35} \\
    \bottomrule
  \end{tabular*}
  \par\smallskip
  \begin{minipage}{\linewidth}
    \footnotesize
    Cited is the share of retrieved snippets cited by the adjudicator. Steps count executed code retrievals per group entering the code loop, excluding rounds that only terminate retrieval. Calls include retrieval and adjudication.
  \end{minipage}
\end{table}

\paragraph{RQ3.1: Retrieval and evidence use}
Generating tools increased the target symbol hit rate under both strategies (Table~\ref{tab:feedback-cells}).
The gain was 7.41 percentage points in the open loop (F versus E) and 7.90 points in the closed loop (D versus C).
Closing the loop had little effect on symbol hits but increased the fraction of retrieved snippets that the adjudicator cited.
With generated tools, the agent retrieved 55.9\% fewer snippets (4,583 versus 10,403).
The adjudicator cited fewer snippets in absolute terms (1,601 versus 2,302), but a larger share of those retrieved (34.9\% versus 22.1\%).
The same pattern held for predefined tools.
Citation rates measure explicit use; an uncited snippet may still have informed an intermediate decision.

\paragraph{RQ3.2: Interaction in detection performance}
For a metric $M$, we measured the interaction as the difference between the gains from closing the loop with generated and predefined tools:
\[
  I_M = (M_{\mathrm{D}}-M_{\mathrm{F}}) - (M_{\mathrm{C}}-M_{\mathrm{E}}).
\]
For accuracy and F1, a positive interaction indicates a larger gain from closing the loop with generated tools.
On the original labels, $\mathrm{VPS}=2\,\mathrm{Accuracy}-1$ in proportion units because every pair contains one positive and one negative version.
We therefore report VPS in Table~\ref{tab:feedback-cells} but omit its redundant contrast from Table~\ref{tab:feedback-contrasts}.

\begin{table}[!ht]
  \caption{Effect of closing the loop by tool type and the interaction between the two factors (RQ3).}
  \label{tab:feedback-contrasts}
  \centering
  \footnotesize
  \setlength{\tabcolsep}{2pt}
  \renewcommand{\arraystretch}{1.10}
  \begin{tabular*}{\linewidth}{@{\extracolsep{\fill}}lrrr@{}}
    \toprule
    Metric & Generated ($\mathrm{D}-\mathrm{F}$) & Predefined ($\mathrm{C}-\mathrm{E}$) & Interaction ($I_M$) \\
    \midrule
    Symbol hit rate & $+1.06\;[-1.86, 4.73]$ & $+0.57\;[-2.06, 3.28]$ & $+0.49\;[-3.70, 5.54]$ \\
    Citation rate & $\mathbf{+12.81}\;[11.21, 14.26]$ & $\mathbf{+11.72}\;[9.93, 13.51]$ & $+1.08\;[-0.71, 2.83]$ \\
    Accuracy & $\mathbf{+10.12}\;[3.98, 16.67]$ & $-2.98\;[-9.52, 3.12]$ & $\mathbf{+13.10}\;[4.38, 22.54]$ \\
    F1 & $\mathbf{+9.09}\;[3.20, 15.78]$ & $-1.40\;[-8.07, 4.73]$ & $\mathbf{+10.50}\;[2.44, 19.83]$ \\
    Steps/group & $\mathbf{-2.21}\;[-2.27,-2.12]$ & $\mathbf{-2.01}\;[-2.11,-1.91]$ & $\mathbf{-0.19}\;[-0.26,-0.12]$ \\
    Calls/version & $\mathbf{-8.34}\;[-9.91,-6.81]$ & $\mathbf{-6.20}\;[-8.03,-4.44]$ & $\mathbf{-2.14}\;[-2.82,-1.36]$ \\
    \bottomrule
  \end{tabular*}
  \par\smallskip
  \begin{minipage}{\linewidth}
    \footnotesize
    Entries give estimates and 95\% CIs. The first four rows report percentage-point differences.
    Bold estimates have CIs that exclude zero. We computed all contrasts before rounding.
  \end{minipage}
\end{table}

With generated tools, closing the loop raised accuracy from 60.7\% to 70.8\%, a gain of 10.12 percentage points (Table~\ref{tab:feedback-contrasts}).
This gain reflected both fewer false positives (32 versus 41) and fewer false negatives (17 versus 25).
With predefined tools, the estimated change in accuracy was $-2.98$ points, with a CI spanning zero.
The interaction was positive for both accuracy (13.10 points, 95\% CI: $[4.38, 22.54]$) and F1 (10.50 points, 95\% CI: $[2.44, 19.83]$).
Generating tools alone did not yield a detectable accuracy gain under the fixed plan (F versus E: $-2.98$ points, 95\% CI: $[-10.09, 4.12]$).

The open-loop agent can tailor a tool to each initial question, but it cannot pursue a new question raised by the answer.
The closed-loop agent with predefined tools can revise the question, but its available operations remain fixed.
\sys{} can revise both \emph{what to retrieve} and \emph{how to retrieve it} as evidence accumulates.
The positive interaction is consistent with these capabilities complementing each other.

\paragraph{RQ3.3: Computational effort}
With generated tools, closing the loop reduced code retrievals from 3.99 to 1.79 per group and backend model calls from 44.69 to 36.35 per function version.
The reduction in calls exceeded that with predefined tools by 2.14 calls per version.
We estimated 7.5\% fewer tokens for D than for F, but this estimate depends on how we account for missing usage records.
Appendix~\ref{app:feedback} reports results under revised labels and sensitivity analyses for sample selection and token accounting.

\paragraph{Answer to RQ3}
Tool generation improved symbol retrieval under both strategies, but its accuracy benefit depended on whether the agent could respond to the evidence it found.
Combining generated tools with closed-loop retrieval improved accuracy and F1 while requiring fewer model calls than either variant alone.

\section{Discussion}
\label{sec:discussion}

\subsection{From Static Context Extraction to On-Demand Context Construction}
\label{sec:discussion-context}

Call graphs and data dependencies identify code that is structurally related to a target function.
Whether that code answers a question about the function depends on the hypothesis under consideration.
One hypothesis may require evidence about the inputs that callers can supply, whereas another may depend on whether an implementation provides a guarantee stated in an interface specification.
The same target function can therefore give rise to distinct information needs.

In RQ2, the static baseline ranked candidate snippets by relevance to each hypothesis.
It returned context at every step, yet the adjudicator cited only 17.8\% of the retrieved snippets (Table~\ref{tab:acquisition-cost}).
Under the original PrimeVul labels, accuracy was 62.5\% both with and without this additional context (Table~\ref{tab:acquisition-detection}).
Ranking can change which of the available snippets the model sees, but it cannot recover evidence that the extraction rules omitted.

\sys{} instead starts with the question that the available evidence leaves open.
The planner identifies the missing information, and the builder generates a retrieval tool for that specific need.
This allows the hypothesis to guide both the selection of evidence and the procedure used to obtain it.

\subsection{Complementarity of Tool Generation and Iterative Feedback}
\label{sec:discussion-feedback}

The factorial study in RQ3 separates two decisions that an agent makes during context acquisition: \emph{what to retrieve} and \emph{how to retrieve it}.
Under a fixed plan, generated tools located the requested symbols more often than predefined tools, but the higher hit rate did not translate into higher accuracy.
With predefined tools, closing the loop reduced the number of retrieval steps and increased the fraction of snippets cited, again without improving accuracy (Table~\ref{tab:feedback-cells}).
The positive interaction in Table~\ref{tab:feedback-contrasts} suggests that the value of either capability depends on the other.

Figure~\ref{fig:retrieval-trace} illustrates why these decisions can be difficult to make independently.
In the \texttt{libmobi} example, the first retrieval exposed the beginning of a function near the end of a returned window.
Neither the original request nor the first tool named that function.
The planner used the newly observed name to set the next goal, and the builder generated a tool to locate the function by name.
Thus, the first retrieval supplied part of the specification for the second tool.

An open-loop plan must anticipate such follow-up questions before the relevant evidence is available.
A closed-loop agent with predefined tools can ask a new question, but must express it through the operations at its disposal.
\sys{} can revise the question and construct a new operation in response to the same observation.
The experiment measures the combined effect of this strategy, including intermediate evidence synthesis, information transfer between loops, and early stopping.
It does not isolate the contribution of any one of these operations.

\subsection{Context Size and Detection Effectiveness}
\label{sec:discussion-size}

A larger context window increases how much code a model can read at once.
It leaves open which parts of a repository merit inspection and when the agent has enough evidence to decide.
When both variants generated tools, the closed-loop variant retrieved 55.9\% fewer snippets than the open-loop variant (4,583 versus 10,403) and achieved 10.12 percentage points higher accuracy under the original labels.
The adjudicator cited a larger fraction of a smaller collection, even though it cited fewer snippets in absolute terms.

These results suggest that acquiring more context need not improve detection.
They do not establish that the omitted snippets were irrelevant.
A passage can help the planner rule out a line of inquiry or identify a new dependency without appearing in the final justification.
Citation rates alone cannot capture these intermediate uses of evidence.

\sys{} separates the scope of a search from the amount of text the planner reads in a round.
A generated tool can search across the repository, while the planner works with bounded passages, retained facts, and an index of prior retrievals.
The planner must therefore decide both where to look next and whether further retrieval is likely to change the assessment.

\subsection{Limitations and Future Directions}
\label{sec:discussion-limitations}

First, the initial hypotheses determine which questions the agents investigate.
If the initial analysis overlooks a potential problem, subsequent retrieval may never seek the evidence needed to recognize it.
One direction for future work is to let new evidence prompt the agents to revise existing hypotheses or propose additional ones.

Second, retrieving relevant evidence and interpreting it correctly are distinct challenges.
Of the 67 pairs with opposite labels after review, \sys{} classified both versions correctly in 36 pairs and reversed the labels in one.
For the remaining 30 pairs, it assigned the same label to both versions.
Thus, most pairwise failures arose when the detector did not distinguish the two versions.
An important next step is to determine how often these failures reflect missing evidence and how often the model misinterprets evidence already available to it.

Finally, generating tools and conducting multiple retrieval rounds incur additional costs.
Although \sys{} required fewer backend model calls than the other iterative configurations, it required substantially more calls than either static retrieval or no additional retrieval.
Reusing tools, sharing evidence across hypotheses, and adapting retrieval budgets to unresolved questions may reduce this overhead.

\section{Conclusion}
\label{sec:conclusion}

We presented \sys{}, a multi-agent framework that acquires context on demand through iterative tool generation.
Starting from a vulnerability hypothesis, the agents identify what remains unknown and generate tools to obtain the missing evidence.
Two complementary loops examine project-level constraints and their implementation in source code.
Evidence from one round can change both the question the agents ask next and the tool they construct to answer it.

We evaluated \sys{} on 168 function versions from 30 open-source projects in a repository-level dataset derived from PrimeVul.
Under the revised labels, \sys{} achieved the highest accuracy and F1 score among the methods evaluated.
Using the original labels, our factorial study found a significant positive interaction between tool generation and iterative feedback for both accuracy and F1.

These findings suggest that a central challenge in repository-level vulnerability detection is recognizing how information needs change as the analysis proceeds.
By adapting both retrieval goals and tools, \sys{} can follow dependencies that become apparent only after retrieval begins.

\bibliographystyle{ACM-Reference-Format}
\bibliography{references}

@inproceedings{steenhoek2025closing,
  author    = {Benjamin Steenhoek and Kalpathy Sivaraman and Renata Saldivar Gonzalez and Yevhen Mohylevskyy and Roshanak Zilouchian Moghaddam and Wei Le},
  title     = {Closing the Gap: A User Study on the Real-world Usefulness of {AI}-powered Vulnerability Detection \& Repair in the {IDE}},
  booktitle = {2025 IEEE/ACM 47th International Conference on Software Engineering (ICSE)},
  publisher = {IEEE},
  address   = {Piscataway, NJ, USA},
  year      = {2025},
  pages     = {1--13},
  doi       = {10.1109/ICSE55347.2025.00126}
}

@article{yang2026context,
  author     = {Yixin Yang and Bowen Xu and Xiang Gao and Hailong Sun},
  title      = {Context-Enhanced Vulnerability Detection Based on Large Language Models},
  journal    = {ACM Transactions on Software Engineering and Methodology},
  year       = {2026},
  volume     = {35},
  number     = {8},
  articleno  = {234},
  numpages   = {47},
  doi        = {10.1145/3779222}
}

@article{zhu2026vulinstruct,
  author  = {Hao Zhu and Jia Li and Cuiyun Gao and Jiaru Qian and Yihong Dong and Huanyu Liu and Lecheng Wang and Ziliang Wang and Xiaolong Hu and Ge Li},
  title   = {{VulInstruct}: Teaching {LLMs} Root-Cause Reasoning for Vulnerability Detection via Security Specifications},
  journal = {Proceedings of the ACM on Software Engineering},
  year    = {2026},
  volume  = {3},
  number  = {FSE},
  pages   = {2813--2834},
  doi     = {10.1145/3808132}
}

@inproceedings{wang2026vulagent,
  author    = {Ziliang Wang and Ge Li and Jia Li and Hao Zhu and Zhi Jin},
  title     = {{VulAgent}: Hypothesis-Validation Driven Multi-Agent Architecture for Vulnerability Detection},
  booktitle = {Findings of the Association for Computational Linguistics: ACL 2026},
  year      = {2026},
  publisher = {Association for Computational Linguistics},
  address   = {San Diego, California, United States},
  pages     = {18598--18616},
  doi       = {10.18653/v1/2026.findings-acl.928}
}

@inproceedings{steenhoek2024deepdfa,
  author    = {Benjamin Steenhoek and Hongyang Gao and Wei Le},
  title     = {Dataflow Analysis-Inspired Deep Learning for Efficient Vulnerability Detection},
  booktitle = {Proceedings of the IEEE/ACM 46th International Conference on Software Engineering},
  series    = {ICSE '24},
  publisher = {Association for Computing Machinery},
  address   = {New York, NY, USA},
  year      = {2024},
  articleno = {16},
  numpages  = {13},
  doi       = {10.1145/3597503.3623345}
}

@inproceedings{wen2026reactvul,
  author    = {Xin-Cheng Wen and Hanyue Luo and Cuiyun Gao and Hao Zhu and Yang Xiao and Ge Li},
  title     = {Perception, Reasoning, and Action: A {ReAct}-Based Vulnerability Detection Framework with Repository-Level Reasoning},
  booktitle = {Proceedings of the 41st IEEE/ACM International Conference on Automated Software Engineering},
  series    = {ASE '26},
  publisher = {Association for Computing Machinery},
  address   = {New York, NY, USA},
  year      = {2026},
  pages     = {3188--3200},
  doi       = {10.1145/3832783.3837547}
}

@inproceedings{sun2026drea,
  author    = {Mingyang Sun and Guozhu Meng},
  title     = {{DREA}: Decoupled Reasoning and Exploration Agents for Repository-Level Vulnerability Detection},
  booktitle = {Proceedings of the 17th International Conference on Internetware},
  publisher = {Association for Computing Machinery},
  address   = {New York, NY, USA},
  year      = {2026},
  pages     = {140--151},
  doi       = {10.1145/3834680.3834721}
}

@inproceedings{ding2025primevul,
  author    = {Yangruibo Ding and Yanjun Fu and Omniyyah Ibrahim and Chawin Sitawarin and Xinyun Chen and Basel Alomair and David Wagner and Baishakhi Ray and Yizheng Chen},
  title     = {Vulnerability Detection with Code Language Models: How Far Are We?},
  booktitle = {2025 IEEE/ACM 47th International Conference on Software Engineering (ICSE)},
  publisher = {IEEE},
  address   = {Piscataway, NJ, USA},
  year      = {2025},
  pages     = {1729--1741},
  doi       = {10.1109/ICSE55347.2025.00038}
}

@inproceedings{fu2022linevul,
  author    = {Michael Fu and Chakkrit Tantithamthavorn},
  title     = {{LineVul}: A Transformer-based Line-Level Vulnerability Prediction},
  booktitle = {Proceedings of the 19th International Conference on Mining Software Repositories},
  series    = {MSR '22},
  publisher = {Association for Computing Machinery},
  address   = {New York, NY, USA},
  year      = {2022},
  pages     = {608--620},
  doi       = {10.1145/3524842.3528452}
}

@misc{li2025correct,
  author       = {Yue Li and Xiao Li and Hao Wu and Minghui Xu and Yue Zhang and Xiuzhen Cheng and Fengyuan Xu and Sheng Zhong},
  title        = {Everything You Wanted to Know About {LLM}-based Vulnerability Detection But Were Afraid to Ask},
  howpublished = {arXiv preprint arXiv:2504.13474},
  year         = {2025},
  doi          = {10.48550/arXiv.2504.13474}
}

@article{du2026vulrag,
  author    = {Xueying Du and Geng Zheng and Kaixin Wang and Yi Zou and Yujia Wang and Wentai Deng and Jiayi Feng and Mingwei Liu and Bihuan Chen and Xin Peng and Tao Ma and Yiling Lou},
  title     = {{Vul-RAG}: Enhancing {LLM}-based Vulnerability Detection via Knowledge-level {RAG}},
  journal   = {ACM Transactions on Software Engineering and Methodology},
  year      = {2026},
  volume    = {35},
  number    = {10},
  articleno = {312},
  numpages  = {25},
  doi       = {10.1145/3797277}
}

@article{wu2025vulnsc,
  author  = {Bozhi Wu and Chengjie Liu and Zhiming Li and Yushi Cao and Jun Sun and Shang-Wei Lin},
  title   = {Enhancing Vulnerability Detection via Inter-procedural Semantic Completion},
  journal = {Proceedings of the ACM on Software Engineering},
  year    = {2025},
  volume  = {2},
  number  = {ISSTA},
  pages   = {825--847},
  doi     = {10.1145/3728912}
}

@inproceedings{guo2025repoaudit,
  author    = {Jinyao Guo and Chengpeng Wang and Xiangzhe Xu and Zian Su and Xiangyu Zhang},
  title     = {{RepoAudit}: An Autonomous {LLM}-Agent for Repository-Level Code Auditing},
  booktitle = {Proceedings of the 42nd International Conference on Machine Learning},
  series    = {Proceedings of Machine Learning Research},
  volume    = {267},
  publisher = {PMLR},
  address   = {Vancouver, Canada},
  year      = {2025},
  pages     = {21083--21100},
  url       = {https://proceedings.mlr.press/v267/guo25n.html}
}

@inproceedings{yao2023react,
  author    = {Shunyu Yao and Jeffrey Zhao and Dian Yu and Nan Du and Izhak Shafran and Karthik Narasimhan and Yuan Cao},
  title     = {{ReAct}: Synergizing Reasoning and Acting in Language Models},
  booktitle = {Proceedings of the Eleventh International Conference on Learning Representations},
  publisher = {OpenReview.net},
  address   = {Kigali, Rwanda},
  year      = {2023},
  numpages  = {33},
  url       = {https://openreview.net/forum?id=WE_vluYUL-X}
}

@inproceedings{qian2023creator,
  author    = {Cheng Qian and Chi Han and Yi Fung and Yujia Qin and Zhiyuan Liu and Heng Ji},
  title     = {{CREATOR}: Tool Creation for Disentangling Abstract and Concrete Reasoning of Large Language Models},
  booktitle = {Findings of the Association for Computational Linguistics: EMNLP 2023},
  publisher = {Association for Computational Linguistics},
  address   = {Singapore},
  year      = {2023},
  pages     = {6922--6939},
  doi       = {10.18653/v1/2023.findings-emnlp.462}
}

@inproceedings{wang2024codeact,
  author    = {Xingyao Wang and Yangyi Chen and Lifan Yuan and Yizhe Zhang and Yunzhu Li and Hao Peng and Heng Ji},
  title     = {Executable Code Actions Elicit Better {LLM} Agents},
  booktitle = {Proceedings of the 41st International Conference on Machine Learning},
  series    = {Proceedings of Machine Learning Research},
  volume    = {235},
  publisher = {PMLR},
  address   = {Vienna, Austria},
  year      = {2024},
  pages     = {50208--50232},
  url       = {https://proceedings.mlr.press/v235/wang24h.html}
}

@inproceedings{lekssays2025llmxcpg,
  author    = {Ahmed Lekssays and Hamza Mouhcine and Khang Tran and Ting Yu and Issa Khalil},
  title     = {{LLMxCPG}: Context-Aware Vulnerability Detection Through Code Property Graph-Guided Large Language Models},
  booktitle = {34th USENIX Security Symposium (USENIX Security 25)},
  publisher = {USENIX Association},
  address   = {Seattle, WA, USA},
  year      = {2025},
  pages     = {489--507},
  url       = {https://www.usenix.org/conference/usenixsecurity25/presentation/lekssays}
}

@inproceedings{wang2026qlcoder,
  author    = {Claire Wang and Ziyang Li and Saikat Dutta and Mayur Naik},
  title     = {{QLCoder}: A Query Synthesizer for Static Analysis of Security Vulnerabilities},
  booktitle = {Proceedings of the Fourteenth International Conference on Learning Representations},
  publisher = {ICLR},
  address   = {Rio de Janeiro, Brazil},
  year      = {2026},
  numpages  = {37},
  url       = {https://proceedings.iclr.cc/paper_files/paper/2026/hash/2adf01ab15adde8820622f7f24bd516b-Abstract-Conference.html}
}
\clearpage
\appendix
\section{Supplementary Analyses for the Factorial Study}
\label{app:feedback}

\paragraph{Revised labels}
All four configurations made the same predictions on the 17 function versions whose labels changed.
Each revision changed an incorrect prediction to a correct one for all four configurations.
Consequently, accuracy rose by 10.12 percentage points in every configuration, leaving the accuracy contrasts and their paired CIs unchanged.
The F1 interaction under revised labels was 10.32 percentage points (95\% CI: $[2.86, 18.75]$).
Table~\ref{tab:feedback-revised} reports the corresponding function-level and pairwise results.

\begin{table}[!ht]
  \caption{Factorial study under revised labels: 168 function versions and 67 opposite-label pairs.}
  \label{tab:feedback-revised}
  \centering
  \footnotesize
  \setlength{\tabcolsep}{2pt}
  \renewcommand{\arraystretch}{1.08}
  \begin{tabular*}{\linewidth}{@{\extracolsep{\fill}}lrrrrrrrrrrr@{}}
    \toprule
    & \multicolumn{4}{c}{Counts} & \multicolumn{4}{c}{Function level (\%)} & \multicolumn{3}{c}{Pair level (\%)} \\
    \cmidrule(lr){2-5}\cmidrule(lr){6-9}\cmidrule(l){10-12}
    Configuration & TP & TN & FP & FN & Acc. & P & R & F1 & P-C & P-R & VPS \\
    \midrule
    E: Predefined, open   & 76 & 48 & 25 & 19 & 73.8 & 75.2 & 80.0 & 77.6 & 38.8 & 4.5 & 34.3 \\
    F: Generated, open    & 73 & 46 & 27 & 22 & 70.8 & 73.0 & 76.8 & 74.9 & 35.8 & 7.5 & 28.4 \\
    C: Predefined, closed & 77 & 42 & 31 & 18 & 70.8 & 71.3 & 81.1 & 75.9 & 32.8 & 4.5 & 28.4 \\
    D: \sys{}             & 81 & 55 & 18 & 14 & 81.0 & 81.8 & 85.3 & 83.5 & 53.7 & 1.5 & 52.2 \\
    \bottomrule
  \end{tabular*}
\end{table}

\paragraph{Sensitivity to sample selection}
In a post hoc check, we excluded the 20 versions used during development.
On the remaining 148 versions from 28 repositories, accuracy under the original labels was 64.9\% for E, 61.5\% for F, 60.8\% for C, and 69.6\% for D.
Using the same paired bootstrap procedure on these 28 repositories, the gain for D over F was 8.11 percentage points (95\% CI: $[2.31, 14.13]$), and the interaction was 12.16 points (95\% CI: $[3.16, 22.06]$).
Separately, removing each of the 30 repositories in turn from the full dataset yielded interaction estimates between 10.98 and 15.33 points.

\paragraph{Token accounting}
We revisited the initial token estimates after the experiments, counting planning calls even when the agent retrieved nothing.
We charged each open-loop configuration the full cost of its shared plan.
For missing usage records, we estimated input and output tokens from archived text lengths and role-specific token-to-character ratios.
For 31 calls that reached the reasoning limit without returning a reasoning count, we used the configured limit.
These estimates exclude the shared front end and external retries.

The revised estimates were 171,498, 195,241, 174,919, and 180,546 tokens per version for E, F, C, and D, respectively.
Recorded usage accounted for 76.4\%, 79.7\%, 51.6\%, and 14.3\% of these totals.
For the closed-loop comparison in RQ2, the revised estimate for D exceeded C by 5,627 tokens (95\% CI: $[262, 12{,}239]$).
For RQ3, the estimated difference between D and F was $-14{,}695$ tokens (95\% CI: $[-24{,}974,-3{,}954]$), with an interaction of $-18{,}116$ tokens (95\% CI: $[-27{,}456,-9{,}197]$).

\paragraph{Sensitivity to missing usage}
The bootstrap intervals capture variation across repositories, conditional on the token estimates.
Increasing only the imputed input and output tokens for D by 5\% shifted the CI for $\mathrm{D}-\mathrm{F}$ to $[-17{,}411,4{,}775]$ tokens.
At 10\%, the interval for the token interaction also included zero ($[-12{,}199,7{,}602]$).
We therefore rely on executed retrieval steps and model calls, rather than estimated token savings, to compare computational effort.

\end{document}